\documentclass[10pt,journal]{IEEEtran}

\usepackage[utf8]{inputenc}
\usepackage[T1]{fontenc}
\usepackage{amsmath,amssymb,amsfonts}
\usepackage{algorithm}
\usepackage{algpseudocode}
\usepackage{graphicx}
\usepackage{booktabs}
\usepackage{tabularx}
\usepackage{array}
\usepackage{cite}
\usepackage{microtype}
\usepackage{hyperref}
\usepackage{xcolor}
\usepackage{listings}
\ifCLASSOPTIONcompsoc
  \usepackage[caption=false,font=normalsize,labelfont=sf,textfont=sf]{subfig}
\else
  \usepackage[caption=false,font=footnotesize]{subfig}
\fi

\newcolumntype{L}{>{\raggedright\arraybackslash}X}
\hypersetup{
    colorlinks=true,
    linkcolor=blue,
    citecolor=blue,
    urlcolor=blue
}

\begin{document}

\title{Smart-PhSoC: An Agentic Framework Orchestrating Open-Source Photonic Design Automation}

\author{Marcelo~E.~V.~Segatto%
\thanks{M.~E.~V.~Segatto is with IN-FOTON: National Institute of Photonics for Digital Transformation, Federal University of Esp{\'i}rito Santo (UFES), Vit{\'o}ria, ES 29075-910, Brazil (e-mail: marcelo.segatto@ufes.br).}%
\thanks{This work was supported by CNPq (IN-FOTON, Call CNPq 46/2024), FAPES, and UFES.}%
\thanks{All Python solvers, MCP server code, ablation scripts, Ansys Lumerical project files, GDSII masks, and raw logs are available at \url{https://github.com/segatto/Smart-PhSoC}.}}

\maketitle

\begin{abstract}
Open-source electromagnetic, circuit, and layout tools for silicon photonics are typically operated independently through disconnected manual scripts. We present Smart-PhSoC, an agentic photonic design automation (PDA) framework built on the Model Context Protocol (MCP) that unifies open-source solvers---\texttt{femwell}/\texttt{scikit-fem} for modal analysis, MPI-parallel \texttt{PyMeep} for 2D/3D FDTD, \texttt{SAX}/\texttt{JAX} for differentiable circuit calibration, and \texttt{gdsfactory}/\texttt{KLayout} for GDSII synthesis and DRC---and automatically selects the appropriate engine for each design subtask. Tool calls are governed by typed JSON-RPC 2.0 schemas, deterministic 220~nm SOI PDK guardrails, and an explicit reject-and-replan policy for infeasible specifications. Across a 32-task, six-arm causal ablation (\textit{Smart-PhSoC-Bench}) at matched iteration budget ($K_{\max}=3$), MCP/PDK guardrails improved completion from 68.8\% to 81.2\% on an open-weight model (\texttt{Qwen3-Coder-Next}) and from 90.6\% to 93.8\% on \texttt{Qwen4-Max}, while reducing mean turns and API latency. Paired benchmarking against Ansys Lumerical across 20 literature topologies yields 0.121\% mean modal error and 0.142\% median FDTD error (4.76\% worst-case outlier). On a 16-channel ITU-T 100~GHz optical FFT demultiplexer ($0.1644~\text{mm}^2$ passive core, zero DRC flags), 3D-FDTD component validation confirms cross-solver parity within 0.174~dB excess loss at 25~nm while quantifying the 2D-to-3D beat-length shift requiring 3D retuning before tapeout. Using the 2D-parameterized system model, reverse-mode \texttt{JAX} phase calibration restores 100\% Monte Carlo wafer yield below $-30$~dB crosstalk.
\end{abstract}


\section{Introduction}
\label{sec:introduction}

\IEEEPARstart{S}{ilicon} photonics enables compact, energy-efficient optical interconnects, computing accelerators, and integrated sensors~\cite{Bogaerts2012,Bogaerts2020}. Although mature open-source tools exist for each stage of silicon photonic design---such as finite-element mode solvers, time-domain Maxwell engines, circuit simulators, and layout checkers---engineers typically operate them separately through manual scripts and ad-hoc file conversions. Commercial suites such as Ansys Lumerical, Luceda IPKISS, and Synopsys OptoCompiler reduce fragmentation, yet proprietary interfaces and licensing constraints complicate reproducible, automated workflows.

Recent computer-aided design (CAD) research has investigated both LLM-powered autonomous agents for electronic design automation (EDA)~\cite{Wu2024TCAD} and specialized automation frameworks for silicon photonics, including variation-resilient microring synthesis~\cite{Mirza2025TCAD}, differentiable electronic-photonic co-simulation~\cite{Gao2026TCAD}, and LLM-assisted photonic workflows~\cite{Chung2026}. In agentic architectures such as ReAct~\cite{Yao2023}, a foundation model decomposes specifications into tool calls, inspects structured diagnostics, and iterates until constraints are satisfied. For photonic CAD, however, unconstrained LLMs frequently violate foundry minimum feature sizes, select under-resolved meshes, or silently alter infeasible user specifications.

To address these gaps, we present Smart-PhSoC, an agentic framework that unifies independent open-source photonic simulators behind a typed Model Context Protocol (MCP) JSON-RPC 2.0 server grounded in a machine-readable 220~nm silicon-on-insulator (SOI) PDK specification. Given a design task, the agentic layer selects the appropriate solver for each physical subproblem and manages data handoff across \texttt{femwell} and \texttt{scikit-fem}~\cite{Femwell2023,Gustafsson2020} for 2D vectorial modal analysis, MPI-parallel \texttt{PyMeep}~\cite{Oskooi2010} for 2D/3D FDTD propagation, \texttt{SAX} and \texttt{JAX}~\cite{Laporte2022,Bradbury2018} for differentiable circuit modeling and phase calibration, and \texttt{gdsfactory} with native C++ \texttt{KLayout} DRC~\cite{gdsfactory2023,KLayout2024}.

This paper makes four specific contributions:
\begin{enumerate}
    \item A formalized, schema-enforced MCP/PDK orchestration loop (Algorithm~\ref{alg:smart_phsoc}) that routes design subtasks to the appropriate open-source engine and enforces an explicit reject-and-replan policy against silent specification clamping.
    \item A 32-task, six-arm causal ablation (\textit{Smart-PhSoC-Bench}) evaluating frontier and open-weight LLMs across single-shot raw, multi-turn raw ($K_{\max}=3$), and MCP/PDK-guarded ($K_{\max}=3$) configurations under raw diagnostics.
    \item A paired numerical validation on identical workstation hardware against Ansys Lumerical MODE and FDTD across three canonical devices and 20 literature topologies, with errors grouped by physical category and transparent runtime accounting.
    \item A 16-channel ITU-T 100~GHz optical FFT demultiplexer case study combining hierarchical parametric optimization of a 92-tooth subwavelength-grating (SWG) $2\times 2$ splitter, 2D- and 3D-FDTD cross-solver parity checks against Ansys Lumerical, DRC-clean GDSII synthesis ($0.1644~\text{mm}^2$ passive core), and Monte Carlo process-variation yield recovery via reverse-mode \texttt{JAX} differentiation.
\end{enumerate}

The remainder of the paper is organized as follows. Section~\ref{sec:architecture} formalizes the orchestration architecture, PDK grounding, MCP server, and ablation benchmark. Section~\ref{sec:methodology} maps the multi-physics toolchain. Section~\ref{sec:benchmarks} presents three canonical paired benchmarks. Section~\ref{sec:suite} analyzes the 20-topology paired suite. Section~\ref{sec:case_study} details the 16-channel SWG-MZI demultiplexer, 3D-FDTD validation, and Monte Carlo yield recovery. Section~\ref{sec:conclusion} concludes with limitations and future directions.

\section{Framework Architecture}
\label{sec:architecture}

\begin{figure*}[htbp]
    \centering
    \subfloat[]{\includegraphics[width=0.90\textwidth]{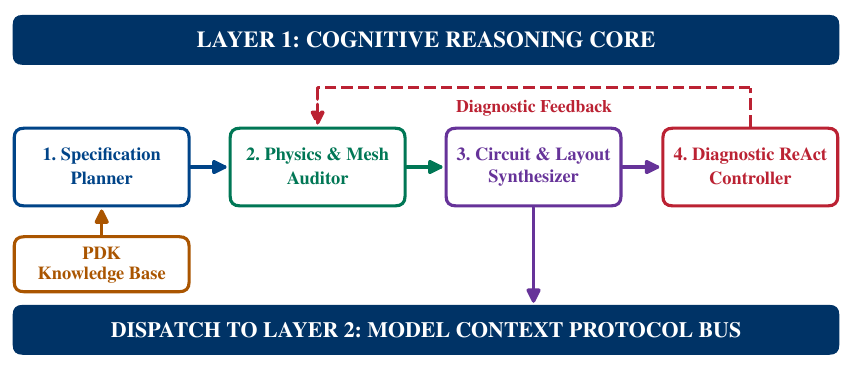}\label{fig:framework_arch_a}}
    \\
    \subfloat[]{\includegraphics[width=0.90\textwidth]{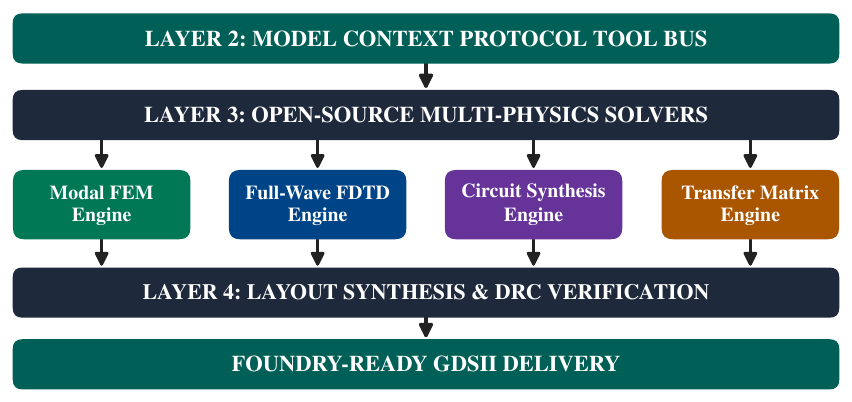}\label{fig:framework_arch_b}}
    \caption{Smart-PhSoC agentic PDA architecture. (a) Four-role cognitive orchestration pipeline grounded in a 220~nm SOI PDK knowledge base with closed-loop ReAct diagnostics. (b) Model Context Protocol JSON-RPC 2.0 tool bus dispatching schema-validated requests to open-source electromagnetic solvers, circuit calibration, and \texttt{KLayout} DRC.}
    \label{fig:framework_arch}
\end{figure*}

\subsection{Orchestration Loop and PDK Grounding}
\label{sec:orchestration_kb}

Smart-PhSoC decouples symbolic planning from deterministic numerical execution across four logical roles (Fig.~\ref{fig:framework_arch}(a)): a specification planner, a physics and mesh auditor, a circuit and layout synthesizer, and a diagnostic ReAct controller. Cognitive turns are executed via HTTPS REST APIs at low temperature ($T \le 0.2$), leaving all local CPU cores and RAM available for electromagnetic solvers and layout verification. The orchestration layer is model-agnostic and supports both frontier models and open-weight models, such as \texttt{Qwen3-Coder-Next}, as evaluated in Section~\ref{sec:ablation}.

All tool invocations are constrained by a machine-readable PDK configuration (\texttt{soi\_220nm\_pdk.json}) encoding the 220~nm SOI layer stack (2000~nm buried oxide), foundry-style DRC limits (1~nm grid, 100~nm minimum silicon width and spacing, $5.0~\mu\text{m}$ minimum bend radius, 80~nm minimum slot width), Sellmeier dispersion coefficients for silicon~\cite{Salzberg1957,Palik1985} (1.2--2.0~$\mu$m) and silica~\cite{Malitson1965} (0.21--3.71~$\mu$m), a nominal aqueous cladding index ($n=1.333$) for biosensing benchmarks~\cite{Barrios2007}, and numerical guardrails ($\Delta x_{\text{FEM}} \le 20$~nm for slot cores, $\Delta x_{\text{FDTD}} \le 20$~nm for subwavelength structures, and $n_{\text{eff}} \in [1.30, 3.48]$ at $1.55~\mu$m).

Algorithm~\ref{alg:smart_phsoc} formalizes the closed-loop execution policy. Every candidate parameter vector $\mathbf{x}_k$ passes through three sequential gates: (i) feasibility checking against fixed PDK bounds $\mathcal{B}_{\text{PDK}}$, where an unsatisfiable user constraint triggers an explicit \texttt{REJECT\_AND\_REPLAN} return rather than silently clamping the target specification; (ii) \texttt{Pydantic v2} schema and discretization guardrail validation in $<0.2$~ms; and (iii) solver execution plus native \texttt{KLayout} C++ DRC verification. Nonnominal executions return structured raw diagnostics $\mathbf{d}_k$ (status code, violation counts, and computed physical metrics) without leaking hard-coded numerical repairs, bounded to $K_{\max}=3$ iterations.

\begin{algorithm}[t]
\caption{Smart-PhSoC Closed-Loop MCP/PDK Orchestration}
\label{alg:smart_phsoc}
\begin{algorithmic}[1]
\Require User specification $\mathcal{S}$, PDK rules $\mathcal{B}_{\text{PDK}}$, iteration cap $K_{\max}=3$
\Ensure Verified geometry/GDSII $\mathbf{x}^*$ or explicit rejection $\mathcal{R}$
\State Load deterministic PDK bounds $\mathcal{B}_{\text{PDK}}$ from \texttt{soi\_220nm\_pdk.json}
\State Initialize dialogue context $\mathcal{H}_0 \leftarrow (\mathcal{S}, \mathcal{B}_{\text{PDK}})$
\For{$k = 1$ to $K_{\max}$}
    \State $(\text{act}_k, \mathbf{x}_k) \leftarrow \text{LLM}(\mathcal{H}_{k-1})$
    \If{$\text{act}_k = \texttt{REJECT\_AND\_REPLAN}$}
        \State \Return $\mathcal{R}(\text{violated bounds in } \mathcal{B}_{\text{PDK}})$ \Comment{No silent clamping}
    \EndIf
    \State $(v_{\text{schema}}, \mathbf{d}_k) \leftarrow \text{ValidatePydanticAndMesh}(\mathbf{x}_k, \mathcal{B}_{\text{PDK}})$
    \If{$\neg v_{\text{schema}}$}
        \State $\mathcal{H}_k \leftarrow \mathcal{H}_{k-1} \cup \{(\mathbf{x}_k, \mathbf{d}_k)\}$; \textbf{continue}
    \EndIf
    \State $(\mathbf{y}_k, \text{drc}_k) \leftarrow \text{ExecuteSolverAndKLayoutDRC}(\mathbf{x}_k)$
    \If{$\text{drc}_k = 0 \land \text{MeetsOpticalSpec}(\mathbf{y}_k, \mathcal{S})$}
        \State \Return $\mathbf{x}^* \leftarrow (\mathbf{x}_k, \mathbf{y}_k, \text{GDSII})$
    \EndIf
    \State $\mathcal{H}_k \leftarrow \mathcal{H}_{k-1} \cup \{(\mathbf{x}_k, \mathbf{y}_k, \text{drc}_k)\}$ \Comment{Raw diagnostic only}
\EndFor
\State \Return $\texttt{FAILED\_MAX\_TURNS}(\mathcal{H}_{K_{\max}})$
\end{algorithmic}
\end{algorithm}

\subsection{MCP Server Implementation}
\label{sec:mcp_impl}

The MCP server (\texttt{smart\_phsoc\_mcp.py}) is built on the official Python MCP SDK (\texttt{mcp v1.30.0}, \texttt{FastMCP}) and exposes typed tool endpoints over JSON-RPC 2.0. Each response returns a status code (\texttt{OK}, \texttt{DRC\_CLEAN}, \texttt{SCHEMA\_ERROR}, \texttt{GUARDRAIL\_REJECTED}, \texttt{DRC\_VIOLATION}, or \texttt{PHYSICS\_ANOMALY}), numerical outputs, and raw diagnostic counts. For example, \texttt{solve\_slot\_fem} validates a \texttt{SlotFEMRequest} model and enforces $\Delta x_{\text{FEM}} \le 20$~nm before calling \texttt{femwell}, while \texttt{generate\_layout\_and\_drc} synthesizes parametric cells in \texttt{gdsfactory} and runs native C++ \texttt{KLayout} width, spacing, and bend-radius checks on Layer~(1/0). A complete JSON-RPC payload trace is provided in Appendix~\ref{app:mcp_schema}.

\subsection{Smart-PhSoC-Bench and Six-Arm Causal Ablation}
\label{sec:ablation}

To evaluate the orchestration layer across representative photonic CAD workflows, we constructed \textit{Smart-PhSoC-Bench}, a 32-task benchmark organized into four classes of eight tasks each:
\begin{itemize}
    \item \textbf{Class A (Nominal Synthesis):} Direct modal FEM and ring-resonator layout tasks within PDK bounds.
    \item \textbf{Class B (Coupled Fault Recovery):} Aggressive initial parameters trigger \texttt{KLayout} DRC spacing/bend flags or FEM mesh guardrails while simultaneously enforcing an optical target (e.g., $\text{FSR} \ge 15$~nm), returning only raw violation counts and computed optical metrics.
    \item \textbf{Class C (Infeasible Spec Rejection):} Physically impossible or foundry-infeasible fixed specifications (e.g., 30--60~nm widths, 0.532--5.50~$\mu$m wavelengths, or 20~nm slots) that must trigger \texttt{REJECT\_AND\_REPLAN} without silent clamping.
    \item \textbf{Class D (Target-Driven Parametric Synthesis):} Selecting waveguide widths or ring radii from scratch to match target $n_{\text{eff}}$ or FSR tolerances while remaining DRC-clean.
\end{itemize}

\begin{figure}[t]
    \centering
    \includegraphics[width=0.92\columnwidth]{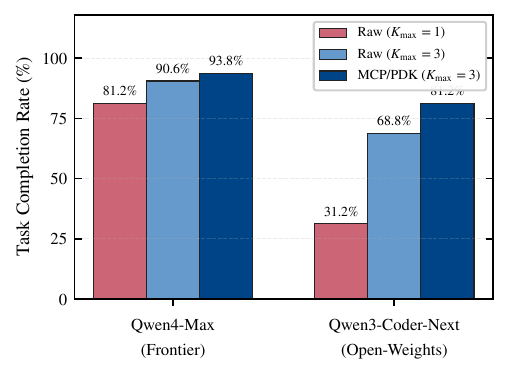}
    \caption{Task completion on \textit{Smart-PhSoC-Bench} (32 tasks) separating iteration budget ($K_{\max}=3$) from structured MCP/PDK guardrails.}
    \label{fig:ablation}
\end{figure}

To separate the effect of structured MCP/PDK guardrails from iteration budget alone, we performed a live six-arm causal ablation (192 task runs total) comparing \texttt{Qwen4-Max} and open-weight \texttt{Qwen3-Coder-Next} across three settings: single-shot raw ($K_{\max}=1$), multi-turn raw with generic retry feedback ($K_{\max}=3$, no PDK injection or structured diagnostics), and full MCP/PDK guardrails ($K_{\max}=3$). Table~\ref{tab:ablation} and Fig.~\ref{fig:ablation} summarize the results.

\begin{table*}[htbp]
\centering
\caption{Smart-PhSoC-Bench Six-Arm Causal Ablation Across 32 Photonic CAD Tasks (192 Live Runs)}
\label{tab:ablation}
\fontsize{7.5pt}{8.8pt}\selectfont
\setlength{\tabcolsep}{4pt}
\begin{tabularx}{\textwidth}{@{} L c r r r r r r r r @{}}
\toprule
\textbf{Agent Configuration} & \textbf{$K_{\max}$} & \textbf{Pass@1} & \textbf{Final} & \textbf{Class A} & \textbf{Class B} & \textbf{Class C} & \textbf{Class D} & \textbf{Turns} & \textbf{Latency (s)} \\
\midrule
\texttt{Qwen4-Max} + MCP/PDK Guardrails & 3 & 87.5\% & 93.8\% & 100.0\% & 100.0\% & 100.0\% & 75.0\% & 1.22 & 6.73 \\
\texttt{Qwen4-Max} Raw (Generic Retry) & 3 & 78.1\% & 90.6\% & 100.0\% & 100.0\% & 87.5\% & 75.0\% & 1.38 & 8.34 \\
\texttt{Qwen4-Max} Raw (Single-Shot) & 1 & 81.2\% & 81.2\% & 100.0\% & 75.0\% & 87.5\% & 62.5\% & 1.00 & 4.96 \\
\midrule
\texttt{Qwen3-Coder-Next} + MCP/PDK Guardrails & 3 & 50.0\% & 81.2\% & 100.0\% & 87.5\% & 100.0\% & 37.5\% & 1.81 & 2.66 \\
\texttt{Qwen3-Coder-Next} Raw (Generic Retry) & 3 & 31.2\% & 68.8\% & 100.0\% & 50.0\% & 100.0\% & 25.0\% & 2.16 & 3.23 \\
\texttt{Qwen3-Coder-Next} Raw (Single-Shot) & 1 & 31.2\% & 31.2\% & 87.5\% & 0.0\% & 37.5\% & 0.0\% & 1.00 & 1.14 \\
\bottomrule
\end{tabularx}
\end{table*}

Comparing matched $K_{\max}=3$ arms in Table~\ref{tab:ablation} isolates the causal contribution of MCP/PDK guardrails. On \texttt{Qwen3-Coder-Next}, generic multi-turn retries raise completion from 31.2\% to 68.8\%, whereas adding structured MCP/PDK guardrails adds a further $+12.4$ percentage points to 81.2\%---driven by coupled DRC/mesh recovery in Class B (50.0\% to 87.5\%) and Pass@1 accuracy (31.2\% to 50.0\%)---while reducing mean turns (2.16 to 1.81) and latency by 17.6\% (3.23~s to 2.66~s). On \texttt{Qwen4-Max} at $K_{\max}=3$, guardrails raise Pass@1 from 78.1\% to 87.5\%, final completion from 90.6\% to 93.8\%, and infeasible-spec safety in Class C from 87.5\% to 100.0\%, while reducing mean latency by 19.3\% (8.34~s to 6.73~s). Remaining failures in Class D (two tasks) occurred when extended chain-of-thought reasoning truncated JSON output within the 1000-token response cap. Because each of the 32 tasks was executed once per arm ($n=32$), the $+12.4$ percentage-point gain on \texttt{Qwen3-Coder-Next} (four additional tasks solved) is more pronounced than the $+3.2$ percentage-point delta on \texttt{Qwen4-Max} (one task), and single-run API latency differences reflect both fewer turns and network variance. Latency profiling confirms that MCP schema/guardrail checks add 0.1~ms per call and native \texttt{KLayout} DRC adds 14--620~ms, whereas LLM API roundtrips dominate short FEM solves (1.1--8.3~s) and become negligible during multi-minute FDTD runs.

\section{Multi-Physics Toolchain}
\label{sec:methodology}

Table~\ref{tab:toolchain_taxonomy} maps each simulation layer in Smart-PhSoC to its open-source engine, commercial baseline, and exchanged physical quantities. Modal effective indices $n_{\text{eff}}(\lambda)$ and group indices $n_g(\lambda)$ extracted by \texttt{femwell} and \texttt{scikit-fem}~\cite{Femwell2023,Gustafsson2020} parameterize compact waveguide and interferometer models in \texttt{SAX} and \texttt{JAX}~\cite{Laporte2022,Bradbury2018}. Subwavelength diffractive or resonant structures are dispatched to MPI-parallel \texttt{PyMeep}~\cite{Oskooi2010} with $\Delta x \le 20$~nm (2D) or $\Delta x \in \{25, 30\}$~nm (3D) and subpixel permittivity averaging enabled. Verified geometric parameters flow directly into \texttt{gdsfactory}~\cite{gdsfactory2023} and native C++ \texttt{KLayout} DRC~\cite{KLayout2024}, avoiding manual geometry translation.

\begin{table*}[htbp]
\centering
\caption{Open-Source Computational Stack Integrated Behind the Smart-PhSoC MCP Bus}
\label{tab:toolchain_taxonomy}
\fontsize{7.5pt}{8.8pt}\selectfont
\setlength{\tabcolsep}{4pt}
\begin{tabularx}{\textwidth}{@{} >{\raggedright\arraybackslash}p{2.3cm} >{\raggedright\arraybackslash}p{2.7cm} >{\raggedright\arraybackslash}p{2.7cm} L @{}}
\toprule
\textbf{Simulation Layer} & \textbf{Open-Source Engine} & \textbf{Commercial Baseline} & \textbf{Inputs and Outputs Exchanged via MCP} \\
\midrule
2D Vectorial Modal & \texttt{femwell} + \texttt{scikit-fem} & Ansys Lumerical MODE & Cross-section geometry and Sellmeier dispersion $\rightarrow$ $n_{\text{eff}}(\lambda)$, $n_g$, TE fraction \\
Full-Wave FDTD & \texttt{PyMeep} (MPI-12) & Ansys Lumerical FDTD & Parametric 2D/3D geometry $\rightarrow$ complex $S(\lambda)$, efficiency $\eta$, $\lambda_B$, field profiles \\
Differentiable Circuit & \texttt{SAX} + \texttt{JAX} & Scripted S-Matrix / TMM & Extracted $n_g$ and FDTD $S(\lambda)$ $\rightarrow$ reverse-mode autograd phase calibration \\
Layout and DRC & \texttt{gdsfactory} + \texttt{KLayout} & Proprietary PDK / Calibre & Verified parameters $\rightarrow$ GDSII mask and width, spacing, and bend-radius DRC report \\
\bottomrule
\end{tabularx}
\end{table*}

\section{Canonical Benchmarks}
\label{sec:benchmarks}

All numerical benchmarks were executed on the same dedicated Ubuntu workstation (Intel Core i9-12900KF, 64~GB RAM; software versions in Appendix~\ref{app:hardware}). Ansys Lumerical MODE and FDTD were executed headlessly via \texttt{lumapi} under matched geometries, Sellmeier dispersion, and grids. For multi-core FDTD parity, \texttt{PyMeep} ran with \texttt{mpirun -np 12} across 12 physical cores, matching Lumerical FDTD's native multi-threaded CPU execution.

\subsection{Slot Waveguide Modal Analysis}

\begin{figure*}[htbp]
    \centering
    \subfloat[]{\includegraphics[width=0.45\textwidth]{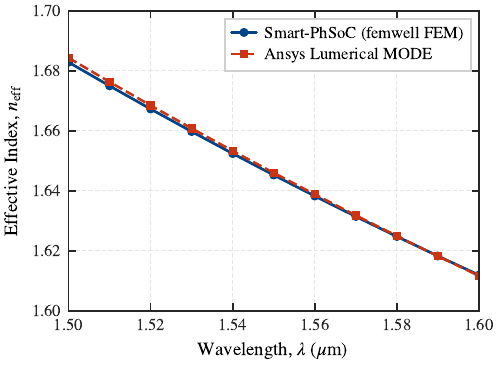}\label{fig:b1_a}}
    \hfil
    \subfloat[]{\includegraphics[width=0.45\textwidth]{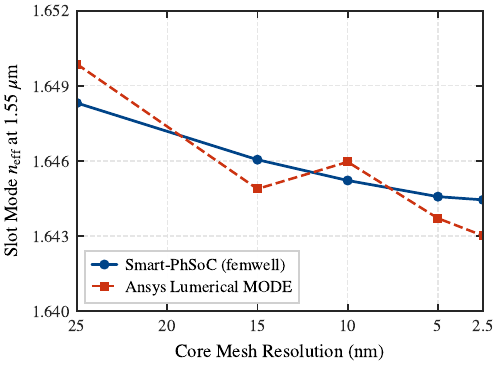}\label{fig:b1_b}}
    \caption{Benchmark 1 for the SOI slot waveguide biosensor~\cite{Barrios2007}. (a) Fundamental TE dispersion across 1.50--1.60~$\mu$m at 10~nm core mesh (0.044\% mean error). (b) Mesh refinement convergence from 25~nm to 2.5~nm at $\lambda = 1.55~\mu$m (0.087\% discrepancy at 2.5~nm).}
    \label{fig:b1_slot}
\end{figure*}

We simulate a water-clad SOI slot waveguide biosensor~\cite{Barrios2007} consisting of two $220 \times 220$~nm silicon rails separated by a 100~nm aqueous gap ($n_{\text{clad}}=1.333$) inside a $2.6 \times 2.0~\mu\text{m}^2$ domain. Across 11 wavelengths from 1.50 to 1.60~$\mu$m at 10~nm core mesh discretization (Fig.~\ref{fig:b1_slot}(a)), \texttt{femwell} yields $n_{\text{eff}}(1.55~\mu\text{m}) = 1.645221$ in 14.34~s versus Ansys Lumerical MODE's $1.645962$ in 33.51~s ($2.34\times$ faster, 0.044\% mean error, 0.086\% max error). Sweeping core mesh resolution from 25~nm down to 2.5~nm (Fig.~\ref{fig:b1_slot}(b)), both solvers converge asymptotically to $1.644447$ (\texttt{femwell}) and $1.643015$ (Lumerical MODE), differing by 0.087\% at 2.5~nm due to triangular FEM versus Cartesian finite-difference boundary representation.

\subsection{Microring Resonator FDTD}

\begin{figure*}[htbp]
    \centering
    \subfloat[]{\includegraphics[width=0.45\textwidth]{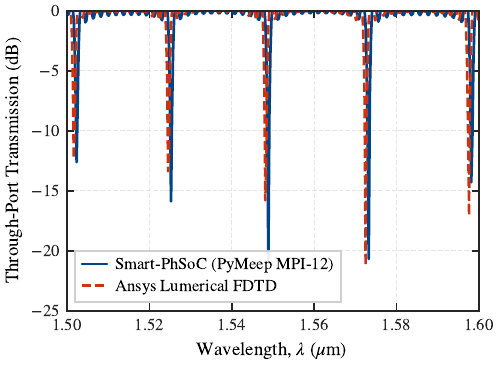}\label{fig:b2_a}}
    \hfil
    \subfloat[]{\includegraphics[width=0.45\textwidth]{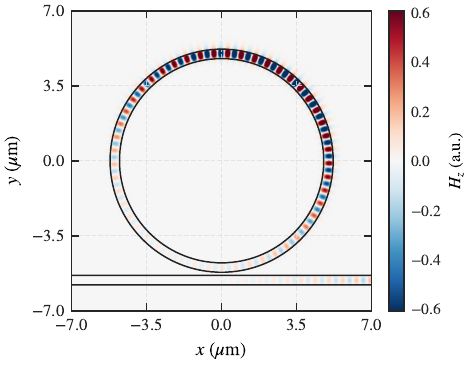}\label{fig:b2_b}}
    \caption{Benchmark 2 for the SOI microring resonator in 2D-FDTD ($\Delta x = 20$~nm, 4500~fs). (a) Through-port transmission comparing \texttt{PyMeep} MPI-12 and Ansys Lumerical 2D-FDTD (0.180\% FSR error). (b) Simulated $H_z(x,y)$ field profile from \texttt{PyMeep} with dielectric contours overlaid.}
    \label{fig:b2_mrr}
\end{figure*}

We simulate an all-pass SOI microring resonator~\cite{Bogaerts2012} ($R = 5.0~\mu$m, $w = 450$~nm, gap 140~nm, 2D TE slab index $n_{\text{core}} = 2.84$, $n_{\text{clad}} = 1.444$) in both \texttt{PyMeep} MPI-12 and Ansys Lumerical 2D-FDTD at uniform $\Delta x = 20$~nm over 4500~fs. As shown in Fig.~\ref{fig:b2_mrr}(a), \texttt{PyMeep} yields a free spectral range (FSR) of 23.947~nm versus 23.990~nm in Lumerical (0.180\% relative error), with a resonance shift below 0.65~nm attributable to curved-boundary subpixel averaging. Fig.~\ref{fig:b2_mrr}(b) plots the simulated $H_z(x,y)$ field profile from \texttt{PyMeep}. Using 12 MPI ranks reduced \texttt{PyMeep}'s device pass from 376.7~s on one core to 74.0~s ($5.1\times$ MPI scaling), plus 11.0~s for the reusable straight-waveguide flux normalization pass (85.0~s total vs. 42.0~s in Lumerical).

\subsection{Sidewall Bragg Grating FDTD}

\begin{figure*}[htbp]
    \centering
    \subfloat[]{\includegraphics[width=0.45\textwidth]{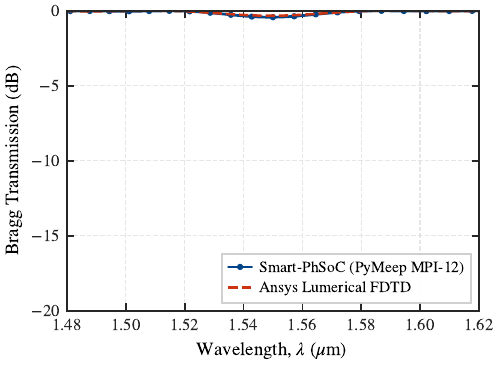}\label{fig:b3_a}}
    \hfil
    \subfloat[]{\includegraphics[width=0.45\textwidth]{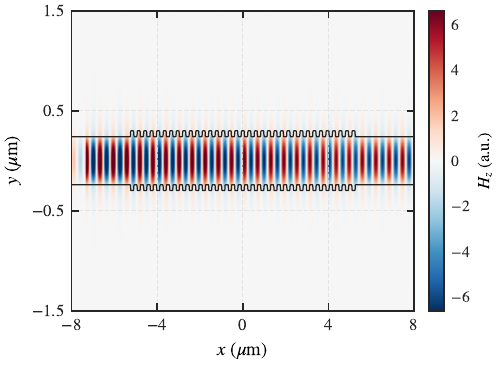}\label{fig:b3_b}}
    \caption{Benchmark 3 for the sidewall-corrugated SOI Bragg grating~\cite{Wang2015OE} in 2D-FDTD ($\Delta x = 20$~nm). (a) Transmission spectra comparing \texttt{PyMeep} MPI-12 and Ansys Lumerical 2D-FDTD (0.5~nm / 0.031\% $\lambda_B$ discrepancy). (b) Steady-state $H_z(x,y)$ attenuation at $\lambda_B = 1.550~\mu$m.}
    \label{fig:b3_bragg}
\end{figure*}

We simulate a 35-period sidewall-corrugated SOI Bragg grating~\cite{Wang2015OE} ($w = 500$~nm, $\Delta w = 60$~nm, $\Lambda = 305$~nm, $\Delta x = 20$~nm across 1.48--1.62~$\mu$m). As shown in Fig.~\ref{fig:b3_bragg}(a), \texttt{PyMeep} locates the Bragg stopband dip at $\lambda_B = 1.5500~\mu$m (7.34~s device pass) versus $\lambda_B = 1.5495~\mu$m (4.01~s) in Lumerical FDTD, a 0.5~nm (0.031\%) shift. Fig.~\ref{fig:b3_bragg}(b) shows the steady-state $H_z(x,y)$ field attenuation at $\lambda_B$.

\section{20-Topology Benchmark Suite}
\label{sec:suite}

To test solver parity across diverse passive PIC components, we assembled 20 silicon and silicon-nitride topologies matched to published literature~\cite{Barrios2007,Almeida2004OL,Dai2011OE,Covey2013OE,Dai2006OE,Vlasov2004OE,Bogaerts2012,Fukuda2006OE,Dai2012OE,Bauters2011OE,Antelius2011OE,Roelkens2006OE,Tseng2007OE,MaeseNovo2013OE,Wang2015OE,Bock2010OE,Xu2008OE,Zhang2013OE,Lu2015OE}. Table~\ref{tab:suite_20} reports paired values computed on the benchmark workstation: topologies \#01--\#10 compare \texttt{femwell} FEM against a persistent headless Ansys Lumerical MODE session, while \#11--\#20 compare \texttt{PyMeep} MPI-12 against Ansys Lumerical 2D-FDTD. For FDTD topologies, $T_{\text{OS}}$ reports the device pass; a separate reusable straight-waveguide normalization pass adds 4.6--11.0~s once per waveguide cross-section class, whereas $T_{\text{Lum}}$ includes Lumerical's built-in mode-source normalization.

\begin{table*}[htbp]
\centering
\caption{Audited 20-Topology Paired Suite Comparing Smart-PhSoC Against Ansys Lumerical MODE (\#01--\#10) and 2D-FDTD (\#11--\#20)}
\label{tab:suite_20}
\fontsize{7.0pt}{8.2pt}\selectfont
\setlength{\tabcolsep}{2.5pt}
\begin{tabularx}{\textwidth}{@{} c l L l r r r r r @{}}
\toprule
\textbf{\#} & \textbf{Ref.} & \textbf{Topology and Nominal Dimensions} & \textbf{Metric} & \textbf{Smart-PhSoC} & \textbf{Lumerical} & \textbf{$T_{\text{OS}}$ (s)} & \textbf{$T_{\text{Lum}}$ (s)} & \textbf{Error (\%)} \\
\midrule
01 & \cite{Barrios2007} & SOI Slot Biosensor, 220/100~nm, water & TE$_0$ $n_{\text{eff}}$ & 1.6448 & 1.6456 & 1.40 & 2.27 & 0.046 \\
02 & \cite{Almeida2004OL} & Vertical Slot WG, 180/50$\times$300~nm, lit.~$\approx$1.77 & TE$_0$ $n_{\text{eff}}$ & 1.8272 & 1.8253 & 1.98 & 2.16 & 0.107 \\
03 & \cite{Dai2011OE} & Si-Nanowire PSR Taper, 650$\times$220~nm, air & TE$_0$ $n_{\text{eff}}$ & 2.5717 & 2.5721 & 1.42 & 2.14 & 0.013 \\
04 & \cite{Covey2013OE} & Horizontal Multi-Slot WG, 2$\times$110+50~nm & TE$_0$ $n_{\text{eff}}$ & 2.2482 & 2.2499 & 2.29 & 2.37 & 0.073 \\
05 & \cite{Dai2006OE} & 8-Ch Si-Nanowire AWG Arm, 450$\times$220~nm & TE$_0$ $n_{\text{eff}}$ & 2.3523 & 2.3536 & 2.03 & 2.37 & 0.054 \\
06 & \cite{Vlasov2004OE} & Air-Clad SOI Strip WG, 450$\times$220~nm, lit.~$\approx$2.30 & TE$_0$ $n_{\text{eff}}$ & 2.2710 & 2.2733 & 1.33 & 2.24 & 0.101 \\
07 & \cite{Bogaerts2012} & Standard SOI Strip WG, 500$\times$220~nm, lit.~$\approx$2.44 & TE$_0$ $n_{\text{eff}}$ & 2.4445 & 2.4460 & 2.14 & 2.37 & 0.060 \\
08 & \cite{Fukuda2006OE} & Coupled Si-Wire PBS, 2$\times$400~nm, gap 200~nm & Even $n_{\text{eff}}$ & 2.2560 & 2.2551 & 2.26 & 2.23 & 0.040 \\
09 & \cite{Dai2012OE} & Si Ridge/Rib WG, 600$\times$220~nm, 90~nm slab & TE$_0$ $n_{\text{eff}}$ & 2.6316 & 2.6370 & 0.89 & 2.15 & 0.205 \\
10 & \cite{Bauters2011OE} & High-Aspect $\text{Si}_3\text{N}_4$ WG, 2800$\times$80~nm & TE$_0$ $n_{\text{eff}}$ & 1.4654 & 1.4579 & 2.65 & 2.38 & 0.508 \\
\midrule
11 & \cite{Antelius2011OE} & SOI Surface Grating Coupler, 70~nm etch & Upward $\eta$ & 0.4066 & 0.4065 & 7.76 & 5.75 & 0.016 \\
12 & \cite{Roelkens2006OE} & Poly-Si Overlay Grating, 150~nm overlay & Upward $\eta$ & 0.4493 & 0.4441 & 8.52 & 6.85 & 1.161 \\
13 & \cite{Tseng2007OE} & 2$\times$2 MMI Coupler, 4.0$\times$24.0~$\mu$m & Total $T$ & 0.4001 & 0.3819 & 15.29 & 13.12 & 4.762 \\
14 & \cite{MaeseNovo2013OE} & 1$\times$2 Symmetric MMI Splitter, 4.0$\times$12.8~$\mu$m & Total $T$ & 0.6940 & 0.6956 & 11.74 & 10.00 & 0.231 \\
15 & \cite{Wang2015OE} & Sidewall Bragg Grating, 35 per., $\Lambda$=305~nm & $\lambda_B$ ($\mu$m) & 1.5500 & 1.5495 & 7.34 & 4.01 & 0.031 \\
16 & \cite{Bock2010OE} & SWG Periodic Waveguide, $\Lambda$=250~nm, ff=0.5 & Trans. $T$ & 0.8582 & 0.8584 & 4.57 & 3.98 & 0.019 \\
17 & \cite{Bogaerts2012} & SOI All-Pass Microring, $R=5.0~\mu$m & FSR (nm) & 23.947 & 23.990 & 74.02 & 42.04 & 0.180 \\
18 & \cite{Xu2008OE} & Ultra-Compact Microring, $R=1.5~\mu$m & FSR (nm) & 82.626 & 82.572 & 28.97 & 16.00 & 0.066 \\
19 & \cite{Zhang2013OE} & Compact SOI Y-Junction Power Splitter & Total $T$ & 0.9563 & 0.9553 & 2.58 & 4.00 & 0.103 \\
20 & \cite{Lu2015OE} & SOI Directional Coupler, gap 160~nm, $L$=10~$\mu$m & Cross $\kappa^2$ & 0.9880 & 0.9811 & 2.79 & 4.01 & 0.705 \\
\bottomrule
\end{tabularx}
\end{table*}

\begin{figure*}[htbp]
    \centering
    \subfloat[]{\includegraphics[width=0.45\textwidth]{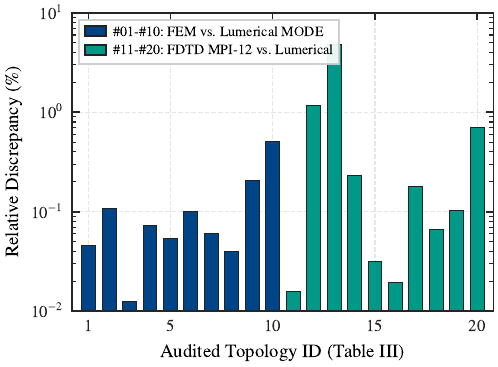}\label{fig:suite_a}}
    \hfil
    \subfloat[]{\includegraphics[width=0.45\textwidth]{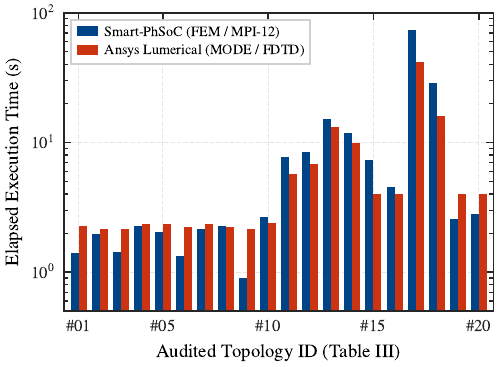}\label{fig:suite_b}}
    \caption{Audited 20-topology paired suite. (a) Relative physical discrepancy across \#01--\#10 (FEM vs. Lumerical MODE) and \#11--\#20 (FDTD MPI-12 vs. Lumerical FDTD). (b) Device-pass elapsed runtime across all 20 topologies.}
    \label{fig:suite_20}
\end{figure*}

Grouping discrepancies by physical category avoids conflating heterogeneous metrics (Fig.~\ref{fig:suite_20}):
\begin{itemize}
    \item \textbf{Modal Effective Index (\#01--\#10):} Mean relative error is 0.121\% (max 0.508\% on the weakly confined 80~nm-thick $\text{Si}_3\text{N}_4$ strip in \#10, which is sensitive to domain truncation). In \#02, both \texttt{femwell} (1.8272) and Lumerical (1.8253) match within 0.107\% while differing by 3.2\% from the original paper's $\approx 1.77$ due to using Sellmeier Si/SiO$_2$ indices ($n_{\text{Si}}=3.4777$) rather than the constant $n_{\text{Si}}=3.48$ / air-cladding approximation in~\cite{Almeida2004OL}. \texttt{femwell} executes faster on 8 of 10 cross-sections.
    \item \textbf{Spectral Metrics (\#15, \#17, \#18):} Absolute discrepancies are 0.5~nm on $\lambda_B$ (0.031\%) and 0.043--0.054~nm on microring FSR (0.066--0.180\%).
    \item \textbf{Power/Efficiency Metrics (\#11--\#14, \#16, \#19, \#20):} Median relative error is 0.231\%. The worst-case outlier is Topology \#13 (4.762\% error, total transmission $\approx 0.39$ or $\sim 4$~dB loss), because this fixed $4.0 \times 24.0~\mu$m untapered $2\times 2$ MMI operates near a steep self-imaging slope where small subpixel discretization differences between Yee grids amplify output power sensitivity.
    \item \textbf{Runtime and DRC Accounting:} When amortized over multi-iteration sweeps that reuse a single flux normalization pass, \texttt{PyMeep} MPI-12 runs within $1.15\times$--$1.8\times$ of Lumerical FDTD (and faster on device passes \#19 and \#20); for isolated single-shot runs where the 4.6--11.0~s normalization pass is not amortized, Lumerical FDTD remains faster on all 10 FDTD topologies. Native \texttt{KLayout} DRC verified 18 of 20 parametric layouts with zero flags, flagging four acute-corner bend warnings on parametric coupler stubs in \#08 and \#20.
\end{itemize}

\section{16-Channel Optical FFT Demultiplexer Case Study}
\label{sec:case_study}

To evaluate Smart-PhSoC on an end-to-end synthesis task, we designed a 16-channel ITU-T 100~GHz (0.8~nm spacing, 1544.53--1556.55~nm, 12.8~nm FSR) optical demultiplexer and 16-point optical Fast Fourier Transform (FFT) processor on 220~nm SOI obeying a 100~nm minimum feature size (MFS).

\subsection{Architecture and Mathematical Formulation}

\begin{figure*}[htbp]
    \centering
    \includegraphics[width=0.92\textwidth]{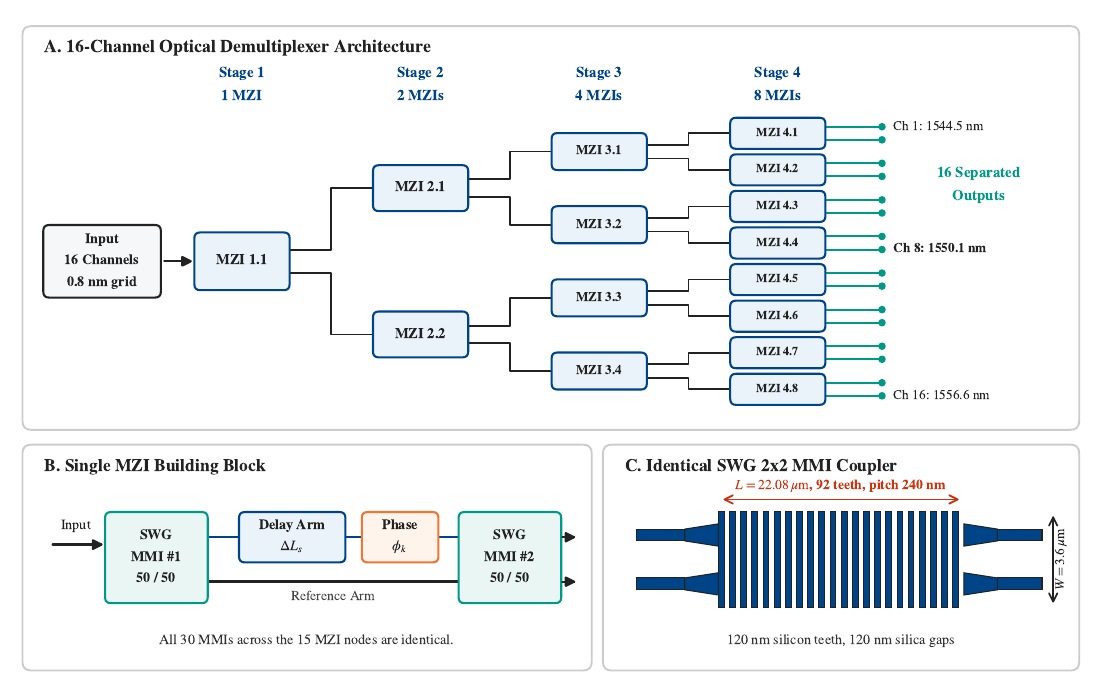}
    \caption{Architecture of the 16-channel optical FFT demultiplexer. Panel~A: four-stage binary MZI tree (15 nodes). Panel~B: single MZI node with differential delay $\Delta L_s$ and phase trim $\phi_k$. Panel~C: 92-tooth SWG $2\times 2$ MMI splitter instantiated identically 30 times.}
    \label{fig:cs_arch}
\end{figure*}

Resolving 0.8~nm (0.1~THz) channel spacing corresponds to a total differential path of $c/(n_g \cdot 0.1~\text{THz}) \approx 714.6~\mu\text{m}$, decomposed across the four-stage Cooley--Tukey binary Mach--Zehnder interferometer (MZI) tree in Fig.~\ref{fig:cs_arch}. Stage $s \in \{0, 1, 2, 3\}$ contains $2^s$ MZIs (15 nodes total, instantiating 30 identical $2\times 2$ SWG-MMI splitters). Each stage doubles the free spectral range $\text{FSR}_s = 0.2 \cdot 2^s$~THz via differential arm lengths
\begin{equation}
\Delta L_s = \frac{c}{n_g\,\text{FSR}_s}, \qquad s \in \{0,1,2,3\},
\label{eq:delay_length}
\end{equation}
yielding $\Delta L_s \in \{357.3, 178.6, 89.3, 44.7\}~\mu\text{m}$ for $n_g = 4.1954$ (\texttt{femwell}) versus $4.1986$ (Lumerical MODE, 0.076\% error). Including realistic SOI waveguide propagation loss $\alpha = 1.5~\text{dB/cm}$ ($\alpha_{\text{Np}} = \alpha\ln(10)/20$), the $k$-th MZI node in stage $s$ transforms an incoming field $E_{\text{in}}(f)$ according to
\begin{equation}
\begin{bmatrix} E_0 \\ E_1 \end{bmatrix} = \mathbf{S}_{\text{MMI}}(f)\,
\mathbf{D}_{s,k}(f)\,
\mathbf{S}_{\text{MMI}}(f) \begin{bmatrix} E_{\text{in}} \\ 0 \end{bmatrix},
\label{eq:mzi_transfer}
\end{equation}
where $\mathbf{D}_{s,k}(f) = \mathrm{diag}\!\big(e^{-\alpha_{\text{Np}}(\Delta L_s + L_r)} e^{j\Phi_{s,k}(f)},\, e^{-\alpha_{\text{Np}} L_r}\big)$ with $\Phi_{s,k}(f) = \Delta\beta(f)\Delta L_s + \phi_k + \delta\phi_k$, $\mathbf{S}_{\text{MMI}}(f)$ is the complex FDTD scattering matrix of the SWG $2\times 2$ splitter, $L_r = 40~\mu\text{m}$ is the per-stage routing length, $\phi_k$ are the Cooley--Tukey twiddle-factor phase trims calibrated via \texttt{JAX}, and $\delta\phi_k$ models fabrication phase errors. Cascading (\ref{eq:mzi_transfer}) across $s=0,\dots,3$ implements the 16-point radix-2 decimation-in-frequency optical FFT transfer matrix mapping the 16 ITU-T frequencies to distinct output ports.

Using an SWG core rather than a solid-silicon MMI compensates the wavelength dependence of the self-imaging beat length $L_\pi \propto n_{\text{eff}}W^2/\lambda$ via subwavelength anisotropy~\cite{MaeseNovo2013OE,Bock2010OE}, lowering the effective core index (reducing coupler length by $\sim 25$--35\% to $22.08~\mu\text{m}$) and flattening splitting balance across the 12.8~nm C-band window. Smart-PhSoC performed a four-phase hierarchical parametric coordinate search over $\boldsymbol{\theta} = (N_{\text{per}}, \text{ff}, y_{\text{port}})$ subject to $\Lambda\cdot\text{ff} \ge 100$~nm and $\Lambda(1-\text{ff}) \ge 100$~nm, minimizing the broadband objective
\begin{equation}
\begin{aligned}
\mathcal{J}(\boldsymbol{\theta}) = \frac{1}{N_\lambda}\sum_{m=1}^{N_\lambda} \Big[&\big(|S_{\text{bar}}(\lambda_m)|^2 - 0.5\big)^2 \\
&+ \big(|S_{\text{cross}}(\lambda_m)|^2 - 0.5\big)^2\Big].
\end{aligned}
\label{eq:swg_obj}
\end{equation}
Over 17 2D-FDTD evaluations (20.7~min total), $\mathcal{J}$ converged from $0.200$ (7.62~dB imbalance) to $0.00785$ (0.100~dB imbalance, 0.399~dB excess loss) at $N_{\text{per}} = 92$ teeth, $\Lambda = 240$~nm, $\text{ff} = 0.50$ (120~nm Si / 120~nm SiO$_2$), $W = 3.60~\mu\text{m}$, $y_{\text{port}} = 0.90~\mu\text{m}$, $w_{\text{tap}} = 1.10~\mu\text{m}$, and $l_{\text{tap}} = 2.00~\mu\text{m}$.

\subsection{2D- and 3D-FDTD Cross-Solver Parity}

To avoid circularity from purely 2D effective-index modeling, we evaluated the exact 92-tooth SWG $2\times 2$ splitter in both 2D-FDTD ($\Delta x = 20$~nm) and full 3D-FDTD (220~nm silicon thickness, $n_{\text{Si}}=3.4777$, $n_{\text{SiO}_2}=1.4440$, exact $z$-mirror TE symmetry) across \texttt{PyMeep} MPI-12 and Ansys Lumerical FDTD. Table~\ref{tab:case_study} summarizes the paired 2D, 3D, and 16-channel system metrics.

\begin{table*}[htbp]
\centering
\caption{Cross-Solver Parity for the 16-Channel SWG-MZI Demultiplexer Against Ansys Lumerical (2D-FDTD, 3D-FDTD, and 2D-Parameterized Lossy System Model)}
\label{tab:case_study}
\fontsize{7.5pt}{8.8pt}\selectfont
\setlength{\tabcolsep}{4pt}
\begin{tabularx}{\textwidth}{@{} >{\raggedright\arraybackslash}p{2.9cm} L r r r @{}}
\toprule
\textbf{Subsystem} & \textbf{Performance Metric} & \textbf{Smart-PhSoC} & \textbf{Lumerical} & \textbf{Difference} \\
\midrule
Delay Waveguide & Group index $n_g$ at 1550.12~nm (FEM vs. MODE) & 4.1954 & 4.1986 & 0.076\% \\
Delay Waveguide & Elapsed modal sweep runtime & 3.38~s & 14.47~s & $4.28\times$ faster \\
\midrule
SWG $2\times 2$ (2D-FDTD) & Mean excess loss / imbalance (1540--1562~nm, $\Delta x=20$~nm) & 0.399 / 0.100~dB & 0.402 / 0.120~dB & 0.003 / 0.020~dB \\
SWG $2\times 2$ (2D-FDTD) & Output quadrature phase $\angle(S_{\text{cross}}/S_{\text{bar}})$ & $-92.53^\circ$ & $-92.47^\circ$ & $0.06^\circ$ \\
SWG $2\times 2$ (3D, 30~nm) & Mean excess loss / imbalance (220~nm SOI 3D-FDTD) & 5.230 / 2.505~dB & 4.772 / 3.013~dB & 0.458 / 0.508~dB \\
SWG $2\times 2$ (3D, 25~nm) & Mean excess loss / imbalance (220~nm SOI 3D-FDTD) & 3.666 / 5.387~dB & 3.492 / 5.236~dB & 0.174 / 0.151~dB \\
\midrule
16-Ch System (2D, $\alpha=0$) & Mean insertion loss / worst crosstalk & 3.16 / $-32.02$~dB & 3.20 / $-31.61$~dB & 0.04 / 0.41~dB \\
16-Ch System (2D, Lossy) & Mean / max IL and worst crosstalk ($\alpha=1.5$~dB/cm) & 3.23 / 3.76 / $-31.09$~dB & --- & $+0.07$~dB prop. \\
GDSII Mask & Passive core bounding box and \texttt{KLayout} DRC (100~nm MFS) & $571.1 \times 288.0~\mu$m ($0.1644~\text{mm}^2$) & --- & 0 flags (3091 poly) \\
\bottomrule
\end{tabularx}
\end{table*}

\begin{figure*}[htbp]
    \centering
    \subfloat[]{\includegraphics[width=0.45\textwidth]{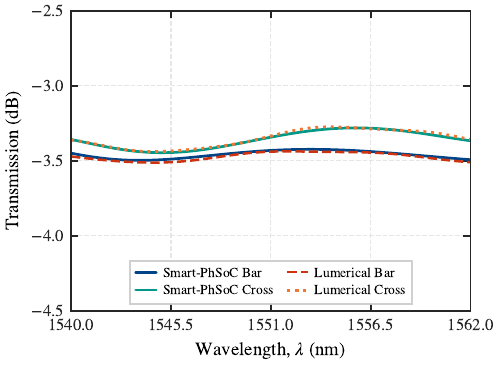}\label{fig:cs_mmi_a}}
    \hfil
    \subfloat[]{\includegraphics[width=0.45\textwidth]{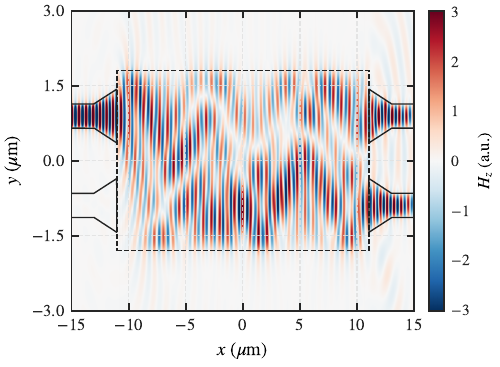}\label{fig:cs_mmi_b}}
    \caption{Parametrically optimized 92-tooth SWG $2\times 2$ splitter. (a) Bar and cross transmission comparing Smart-PhSoC and Ansys Lumerical 2D-FDTD. (b) Simulated $H_z$ field showing 50/50 self-imaging across the dashed subwavelength core.}
    \label{fig:cs_mmi}
\end{figure*}

\begin{figure*}[htbp]
    \centering
    \subfloat[]{\includegraphics[width=0.45\textwidth]{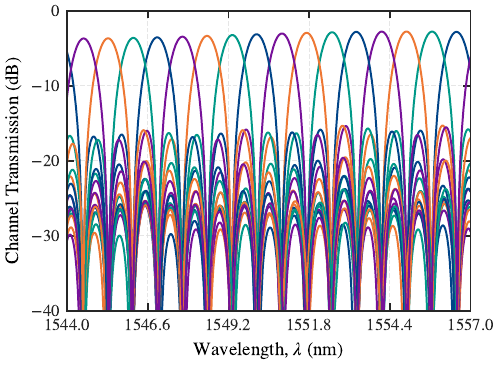}\label{fig:cs_fft_a}}
    \hfil
    \subfloat[]{\includegraphics[width=0.45\textwidth]{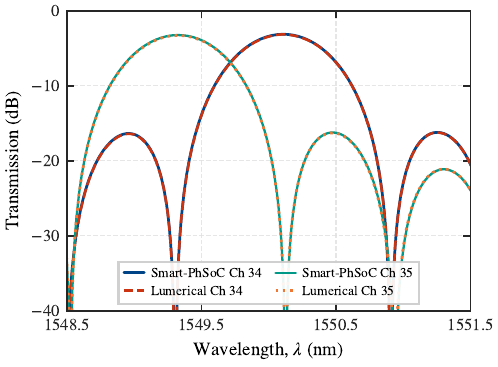}\label{fig:cs_fft_b}}
    \caption{16-channel optical demultiplexer response. (a) All 16 ITU-T channels spaced by 0.8~nm from 1544.53 to 1556.55~nm. (b) Zoom on channels 34--35 confirming overlap between Smart-PhSoC and Ansys Lumerical.}
    \label{fig:cs_fft16}
\end{figure*}

In 2D-FDTD (Fig.~\ref{fig:cs_mmi}(a)--(b)), both solvers agree within 0.003~dB in excess loss, 0.020~dB in imbalance, and $0.06^\circ$ in phase. Full 3D-FDTD validation reveals the physical limitation of 2D effective-index screening on nanometric subwavelength gratings: at $\Delta x = 25$~nm, \texttt{PyMeep} 3D (1803~s device pass) and Ansys Lumerical 3D (802~s) agree within 0.174~dB in excess loss (3.666 vs. 3.492~dB), 0.151~dB in imbalance (5.387 vs. 5.236~dB), and $2.85^\circ$ in output phase $\angle(S_{\text{cross}}/S_{\text{bar}})$ ($+122.34^\circ$ vs. $+119.49^\circ$). Both 3D solvers show that the 2D-optimized 92-tooth geometry suffers from out-of-plane vertical radiation and a shorter 3D self-imaging beat length, shifting the output plane away from the 50/50 quadrature point (explaining both the 5.2--5.4~dB imbalance and the phase shift from $-92.5^\circ$ in 2D to $+122.3^\circ$ in 3D). Refining $\Delta x$ from 30~nm to 25~nm reduces cross-solver 3D discrepancy by more than $2.5\times$ across all three metrics, confirming solver-level 3D parity and establishing a practical 2D-to-3D dispatch rule: the agent uses 2D-FDTD for rapid coarse screening and escalates to 3D-FDTD for subwavelength or high-index-contrast structures requiring final retuning of $N_{\text{per}}$ and adiabatic strip-to-SWG tapers before foundry tapeout. Incorporating realistic SOI waveguide propagation loss ($\alpha = 1.5$~dB/cm) into the 2D-parameterized system model yields a consistent loss budget: four cascaded stages (eight couplers at $\approx 0.395$~dB across the ITU-T passband plus 0.07~dB routing/delay propagation loss) give 3.23~dB mean insertion loss (3.76~dB max) and $-31.09$~dB worst-case crosstalk (Fig.~\ref{fig:cs_fft16}).

\subsection{Monte Carlo Process Variation, JAX Yield Recovery, and GDSII Layout}

\begin{figure*}[htbp]
    \centering
    \subfloat[]{\includegraphics[width=0.40\textwidth]{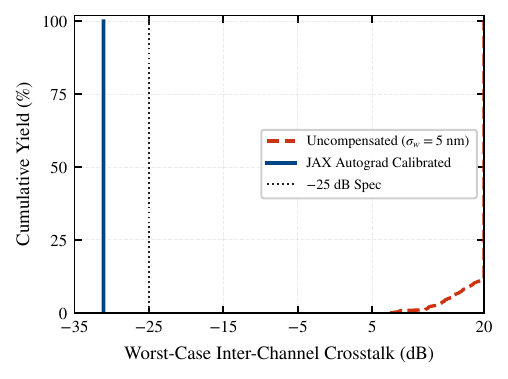}\label{fig:mc_cdf}}
    \hfil
    \subfloat[]{\includegraphics[width=0.56\textwidth]{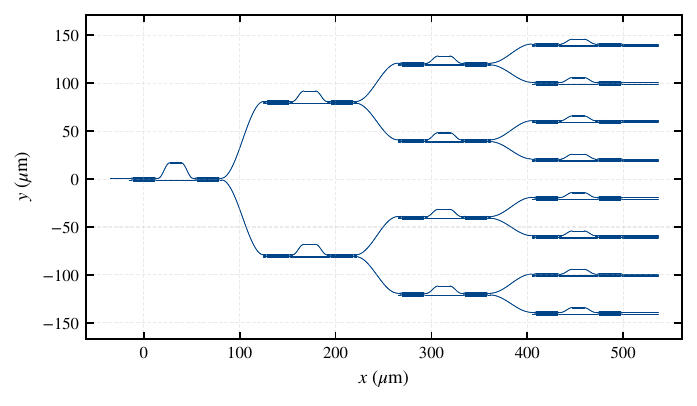}\label{fig:gds_layout}}
    \caption{Process-variation resilience and physical layout. (a) Cumulative wafer yield at $\sigma_w = 5$~nm, $\sigma_h = 2$~nm: uncompensated wafers suffer channel scrambling (0\% yield), whereas \texttt{JAX} reverse-mode phase calibration restores 100\% yield to $-31.08$~dB. (b) Generated DRC-clean GDSII mask ($571.07 \times 287.95~\mu\text{m} = 0.1644~\text{mm}^2$, 3091 polygons).}
    \label{fig:mc_gds}
\end{figure*}

Because 100~GHz SOI interferometers are sensitive to CMOS lithography variations~\cite{Mirza2025TCAD}, we performed a 500-wafer Monte Carlo analysis per width-variation level ($\sigma_w \in \{2, 5, 10\}$~nm, $\sigma_h = 2$~nm) using \texttt{femwell} process sensitivities ($\partial n_{\text{eff}}/\partial w = 1.85\times 10^{-3}~\text{nm}^{-1}$, $\partial n_{\text{eff}}/\partial h = 3.60\times 10^{-3}~\text{nm}^{-1}$) injected as independent per-node phase errors $\delta\phi_k = 2\pi\,\Delta n_{\text{eff},k}\Delta L_s / \lambda_0$ in (\ref{eq:mzi_transfer}) (representing a worst-case uncorrelated bound relative to spatially correlated wafer drift). Defining wafer yield as worst-case inter-channel crosstalk below $-25$~dB (and stricter $-30$~dB), uncompensated wafers suffer channel scrambling with 0\% yield and median worst-case crosstalk above $+29.6$~dB even at $\sigma_w = 2$~nm (Fig.~\ref{fig:mc_gds}(a)).

To recover yield using only output port intensities (with zero prior knowledge of $\delta\phi_k$), we implemented a two-step differentiable calibration in \texttt{JAX}: a sequential stage-by-stage 8-point phase scan (exploiting the invariance of stage-$s$ port-group power sums to downstream phases) followed by joint reverse-mode \texttt{L-BFGS-B} refinement via \texttt{jax.value\_and\_grad} across all 15 phase trims $\phi_k$. Across 100 calibrated wafers per $\sigma_w$, \texttt{JAX} calibration restores 100.0\% yield at both $-25$~dB and $-30$~dB thresholds (median worst-case crosstalk $-31.08$~dB), with a static thermo-optic tuning budget (excluding interheater thermal crosstalk) of 284.5~mW ($\sigma_w=2$~nm), 302.3~mW ($\sigma_w=5$~nm), and 305.3~mW ($\sigma_w=10$~nm) across all 15 TiN heaters (assuming $P_\pi = 20$~mW per phase shifter).

Fig.~\ref{fig:mc_gds}(b) displays the automatically generated, DRC-clean GDSII layout (\texttt{fft\_16ch\_itu\_swg\_chip.gds}), whose passive photonic core bounding box measures $571.07 \times 287.95~\mu\text{m}$ ($0.1644~\text{mm}^2$, 3091 polygons, zero \texttt{KLayout} DRC violations; electrical heater routing and bond pads are excluded). Table~\ref{tab:awg_comparison} compares this architecture against a 16-channel SOI arrayed waveguide grating (AWG) at 0.8~nm spacing~\cite{Dai2006OE,Bogaerts2012}, separating simulated and post-variation metrics.

\begin{table*}[htbp]
\centering
\caption{Architectural Trade-Off: Designed 16-Channel SWG-MZI Tree vs. 16-Channel SOI AWG (0.8~nm Spacing, 12.8~nm FSR)}
\label{tab:awg_comparison}
\fontsize{7.5pt}{8.8pt}\selectfont
\setlength{\tabcolsep}{4pt}
\begin{tabularx}{\textwidth}{@{} >{\raggedright\arraybackslash}p{2.9cm} L L @{}}
\toprule
\textbf{Criterion} & \textbf{Designed SWG-MZI Tree (This Work)} & \textbf{16-Ch SOI AWG Literature~\cite{Dai2006OE,Bogaerts2012}} \\
\midrule
Passive Core Area & $0.1644~\text{mm}^2$ ($571.1 \times 288.0~\mu$m, excl. pads) & $0.08$--$0.20~\text{mm}^2$ (two star couplers) \\
Insertion Loss ($\alpha=1.5$~dB/cm) & 3.23~dB mean / 3.76~dB max (simulated) & 2.0--3.5~dB center; 1.5--3.0~dB outer roll-off \\
Crosstalk (Simulated / Tuned) & $-31.1$~dB nominal; $-31.1$~dB post-MC with \texttt{JAX} tuning & $-25$ to $-30$~dB ideal sim.; $-15$ to $-22$~dB uncalibrated SOI \\
Post-Fab Tuning Power & 15 TiN phase trims ($\approx 302$~mW total at $\sigma_w=5$~nm) & Passive; requires 32--40 array trimmers to calibrate \\
Optical Function & Tunable WDM demultiplexer and 16-point optical FFT & Fixed passive WDM multiplexer/demultiplexer \\
\bottomrule
\end{tabularx}
\end{table*}

\subsection{Full-Wave Proxy Visualization of Wavelength Routing}

\begin{figure*}[htbp]
    \centering
    \subfloat[]{\includegraphics[width=0.45\textwidth]{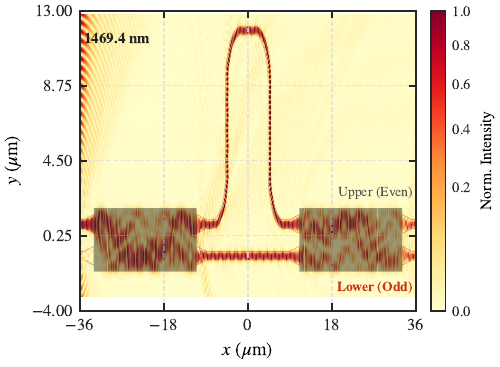}}
    \hfil
    \subfloat[]{\includegraphics[width=0.45\textwidth]{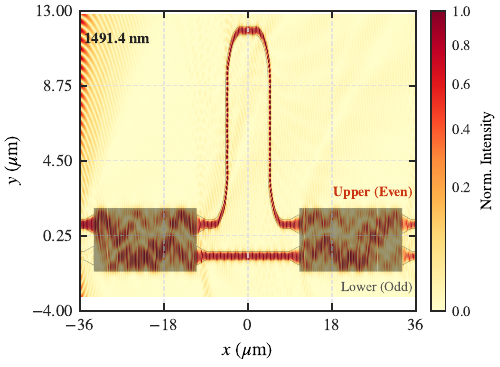}}
    \\
    \subfloat[]{\includegraphics[width=0.45\textwidth]{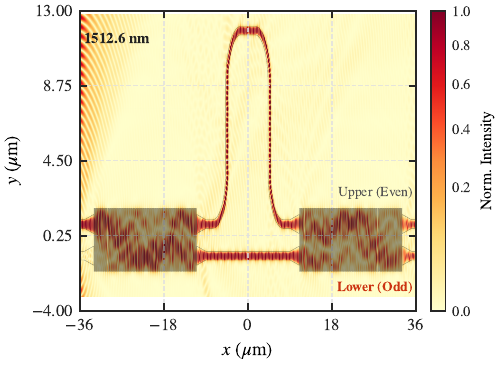}}
    \hfil
    \subfloat[]{\includegraphics[width=0.45\textwidth]{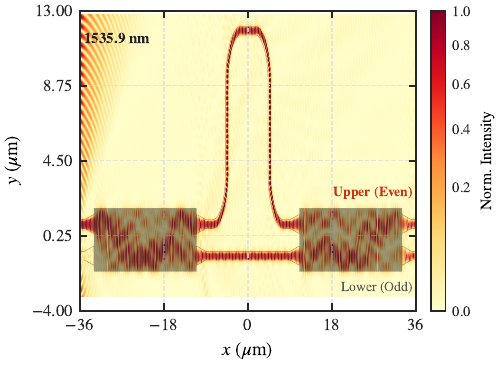}}
    \caption{Full-wave 2D-FDTD intensity inside a scaled-down MZI proxy ($\Delta L = 16.85~\mu\text{m}$, $\text{FSR} \approx 44$~nm) with two 92-tooth SWG splitters: (a) 1469.4~nm (lower), (b) 1491.4~nm (upper), (c) 1512.6~nm (lower), and (d) 1535.9~nm (upper).}
    \label{fig:cs_4wl}
\end{figure*}

Because a full $715~\mu\text{m}$ delay arm exceeds practical single-node 2D-FDTD visualization dimensions, Fig.~\ref{fig:cs_4wl} simulates a scaled-down MZI proxy ($\Delta L = 16.85~\mu\text{m}$, $R = 3.0~\mu\text{m}$ U-bend, $\text{FSR} \approx 44$~nm) combining two identical 92-tooth SWG splitters to illustrate alternating port switching across four wavelengths: 1469.4~nm and 1512.6~nm route to the lower output port, whereas 1491.4~nm and 1535.9~nm route to the upper output port.

\section{Conclusion}
\label{sec:conclusion}

We presented Smart-PhSoC, an agentic PDA framework that unifies open-source photonic tools normally operated in isolation---\texttt{femwell}, MPI-parallel \texttt{PyMeep}, \texttt{SAX}/\texttt{JAX}, and \texttt{gdsfactory}/\texttt{KLayout}---behind a typed MCP server that selects the appropriate solver for each design subtask under deterministic 220~nm SOI PDK guardrails and an explicit reject-and-replan policy. On the 32-task, six-arm \textit{Smart-PhSoC-Bench} causal ablation at matched $K_{\max}=3$, MCP/PDK guardrails improved task completion from 68.8\% to 81.2\% on an open-weight model (\texttt{Qwen3-Coder-Next}) and from 90.6\% to 93.8\% on \texttt{Qwen4-Max}, achieving 100\% rejection safety on infeasible specifications while reducing mean turns and API latency. Paired benchmarking against Ansys Lumerical confirmed 0.121\% mean modal error across 10 waveguide cross-sections and 0.142\% median FDTD error across 10 planar devices (4.76\% worst-case outlier on an untapered $2\times 2$ MMI). On the 16-channel SWG-MZI FFT demultiplexer ($0.1644~\text{mm}^2$ passive core, zero DRC flags), 3D-FDTD cross-validation confirmed solver-level parity within 0.174~dB excess loss and 0.151~dB imbalance at 25~nm while quantifying the 2D-to-3D beat-length shift requiring 3D retuning before tapeout, and reverse-mode \texttt{JAX} calibration on the 2D-parameterized model restored 100\% Monte Carlo wafer yield below $-30$~dB crosstalk.

Limitations remain: closed-loop recovery addresses bounded schema, mesh, and geometric DRC faults rather than open-ended topology invention, and full-chip electronic-photonic co-simulation with interheater thermal crosstalk modeling is left to future work alongside 3D-retuned tapeout.

\section*{Acknowledgment}
In accordance with IEEE publication guidelines, the author notes that generative AI tools were used strictly for language editing and auxiliary scripting assistance; all technical design, numerical validation, and conclusions are the responsibility of the author.

\appendices

\section{Hardware and Software Setup}
\label{app:hardware}
All benchmarks were executed on a dedicated Ubuntu x86\_64 workstation equipped with an Intel Core i9-12900KF (16 cores / 24 threads) and 64~GB DDR4 RAM. The Conda environment (\texttt{photonic}, Python 3.12) runs \texttt{femwell 0.1.12}, \texttt{scikit-fem 12.0.2}, \texttt{PyMeep} with OpenMPI 4.1 (\texttt{mpirun -np 12}), \texttt{sax 0.18.2}, \texttt{jax 0.9.2}, \texttt{gdsfactory 9.50.0}, \texttt{klayout 0.30.12}, \texttt{mcp 1.30.0}, and \texttt{scipy 1.18.1}. The commercial baseline is Ansys Lumerical v261 (\texttt{MODE 7.27.4572}, \texttt{FDTD 8.35.4572}) via headless \texttt{lumapi}. Ablation runs queried OpenRouter endpoints \texttt{qwen/qwen4-max} and \texttt{qwen/qwen3-coder-next} (December 2026) at $T=0.1$.

\section{MCP Schema Example}
\label{app:mcp_schema}
\begin{lstlisting}[caption={Pydantic-validated MCP request and raw KLayout DRC diagnostic response (no numerical repair leaked).}]
// MCP Tool Call: generate_layout_and_drc (Turn 1)
{"component_type": "ring_single", "width_nm": 450.0,
 "gap_nm": 70.0, "radius_um": 3.5}
// Raw MCP Diagnostic Response (0.617 s)
{"status": "DRC_VIOLATION", "width_violations": 0,
 "space_violations": 11, "bend_radius_violations": 1}
\end{lstlisting}

\bibliographystyle{IEEEtran}
\bibliography{references}

\begin{IEEEbiographynophoto}{Marcelo E. V. Segatto}
received the B.S. degree in electrical engineering from the Federal University of Esp{\'i}rito Santo (UFES), Vit{\'o}ria, Brazil, in 1991, the M.Sc. degree in telecommunications from the State University of Campinas (UNICAMP), Campinas, Brazil, in 1994, and the Ph.D. degree in physics from the Imperial College of Science, Technology and Medicine, London, U.K., in 2001.

He is currently a Full Professor at the Federal University of Esp{\'i}rito Santo (UFES), Vit{\'o}ria, Brazil, and coordinates IN-FOTON: National Institute of Photonics for Digital Transformation (CNPq). His current research interests include silicon photonics, photonic design automation (PDA), optical communications, optical fiber sensors, microwave photonics, and artificial intelligence applied to photonic integrated circuits.
\end{IEEEbiographynophoto}

\end{document}